\pdfoutput=1
\documentclass{ceurart}

\providecommand{\Description}[1]{}

\newcommand{\sys}{SetPiece}

\IfFileExists{arxiv/main.tex}{\graphicspath{{arxiv/}}}{}

\begin{document}

\copyrightyear{2027}
\copyrightclause{Copyright for this paper by its authors.
  Use permitted under Creative Commons License Attribution 4.0
  International (CC BY 4.0).}

\conference{Joint Proceedings of the ACM IUI Workshops 2027, February 8--11, 2027, Helsinki, Finland}

\title{Co-Authoring Interactive 3D Scenes with LLM Agents: Editable Layout Plans and Behavior Nodes in a Running Scene}

\author[1]{Phong Nguyen}[orcid=0009-0007-0364-2219, email=24020268@vnu.edu.vn]
\fnmark[1]
\author[1]{Duc Pham}[orcid=0009-0004-2867-3394, email=24022296@vnu.edu.vn]
\fnmark[1]
\author[2,3]{Tuan {Tran Anh}}[orcid=0000-0002-3268-0050,email=tuan.tran@dfki.de]
\fnmark[1]
\author[2,4]{Muhammad {Abu Ahmad}}[orcid=0009-0007-3287-692X,email=muhammad.abu_ahmad@dfki.de]
\author[2]{Arham Ahmed}[orcid=0009-0000-9662-6865,email=arham.ahmed@dfki.de]
\author[5]{Hiep Nguyen}[orcid=0009-0003-0621-1423, email=nguyentrananhiep@kaist.ac.kr]
\author[1]{Phuong Ho}[orcid=0009-0003-3183-7225, email=phuonghd@vnu.edu.vn]
\author[2]{László Kopácsi}[orcid=0000-0003-2387-2015,email=laszlo.kopacsi@dfki.de]
\author[2,3]{Daniel Sonntag}[orcid=0000-0002-8857-8709,email=daniel.sonntag@dfki.de]

\address[1]{VNU University of Engineering and Technology, Hanoi, Vietnam}
\address[2]{German Research Center for Artificial Intelligence (DFKI), Germany}
\address[3]{University of Oldenburg, Oldenburg, Germany}
\address[4]{Osnabrück University, Osnabrück, Germany}
\address[5]{Korea Advanced Institute of Science \& Technology (KAIST), Daejeon, Republic of Korea}

\fntext[1]{These authors contributed equally.}

\begin{abstract}
Agents powered by large language models (LLMs) can generate interactive 3D scenes from natural-language requests, but this form of authoring has several limitations. Natural language can be cumbersome for specifying precise positions, dimensions, and timings; generated implementations may not behave as intended; and users who do not read the generated code have limited means to inspect, correct, or refine the results beyond issuing further requests.
We present \sys, a desktop and virtual reality (VR) authoring system that aims to make authoring with agents more flexible and precise: users can ask the agents for a change or make it by hand, because the agents' work appears in two editable forms. Before objects are generated, the agents can propose a layout plan of labeled 3D boxes that the user can move, rotate, scale, and select. Once a behavior is generated, it appears as a node (in VR, as a panel) whose objects and parameters the user can edit by hand. Generated code is loaded at runtime, so edits take effect without a restart, and code that fails right after loading is rolled back. 
\sys{} also includes built-in tasks with automatic checks. In a desktop study with 22 students, the full system averaged 9.86 of 10 points over 14 problems, against 6.98 for our port of GenAssist with the same language model. Planned headset studies will examine when users work by hand and when they still need the agents or code. Project website: \url{https://setpiece-project.github.io/}
\end{abstract}


\maketitle

\suppressfloats[t]

\section{Introduction}
\label{sec:intro}

Agents powered by large language models (LLMs) can now generate interactive 3D scenes from natural-language requests. In a review of 135 papers on LLMs in extended reality (XR), asset generation was the second-largest of 15 application domains~\cite{Tang2025llm}. However, this form of authoring has several limitations. First, natural language can be cumbersome for specifying precise positions, dimensions, and timings. Second, generated implementations may not behave as intended, so the user's work shifts from writing code to checking it. Checking already took the largest share of time with line-level completion: 21 programmers who each solved one task with Copilot spent 22.4\% of their session time verifying suggestions~\cite{Mozannar2024reading}, and 20 programmers in a second study found errors harder to spot in generated code~\cite{Barke2023grounded}. In a 3D scene, checking can be harder still, because behavior is spatial and shows only while the scene runs: in interviews with 21 creators new to augmented and virtual reality (AR and VR), all 6 domain experts reported trouble with debugging~\cite{Ashtari2020creating}. Third, users who do not read the generated code have limited means to inspect, correct, or refine the results beyond issuing further requests. For example, a user asks for a minecart that jumps a river when clicked, and then wants it to land at a certain spot. This depends on a single number, the launch speed. However, when the agents show only the result, the user can do little more than ask again. Authoring should therefore be flexible, letting the user ask for a change or make it by hand, and precise, letting them set exactly what they mean. Efficient correction, which guidelines for human-AI interaction ask for~\cite{Amershi2019guidelines}, then follows: a small error can have a small fix.

\begin{figure}[ht]
  \centering
  \includegraphics[width=0.8\linewidth]{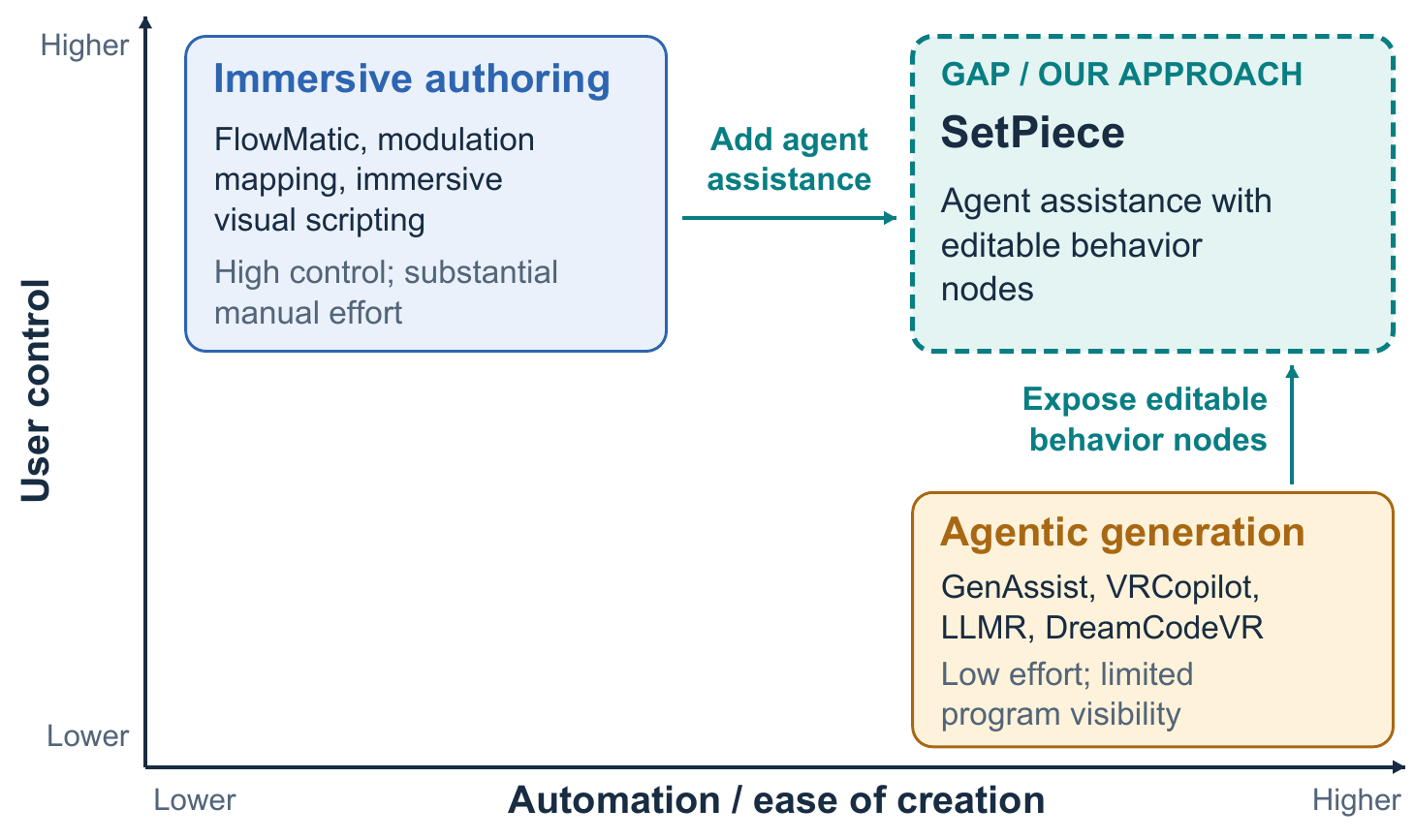}
  \caption{The gap that \sys{} targets (dashed). Immersive authoring tools~\cite{Zhang2020flowmatic, Eroglu2024choose, Zikas2020immersive} give control but take substantial manual effort; agentic generation systems~\cite{Srinidhi2026genassist, Zhang2024vrcopilot, DeLaTorre2024llmr, Giunchi2024dreamcodevr} take little effort but show little of the program behind the scenes. Positions are qualitative and do not encode measured performance.}
  \Description{A two-axis diagram with automation and ease of creation increasing to the right, and user control increasing upward. Immersive authoring appears at the upper left; agentic generation appears at the lower right. A highlighted dashed region at the upper right marks the research gap and our approach. A horizontal arrow adds agent assistance to immersive authoring; a vertical arrow exposes editable behavior nodes in agentic generation.}
  \label{fig:gap}
\end{figure}

This matters especially to developers, who hand work to agents but remain responsible for the result: they need to edit what the agents built, control how it behaves, and judge when to trust it~\cite{Wang2024investigating}. Two common approaches are available to them (Figure~\ref{fig:gap}). With immersive authoring tools, they wire each behavior by hand. The program stays under their control, but the work is repetitive and limited to the components that the tool provides. With agentic generation, they describe what they want. This takes little effort, but the program behind the scenes stays largely hidden, and the main check left to them is to run the scene. Running it shows that something is wrong, but not what or where, and after a further request, the user may not see what else has changed. Bainbridge argued for automation in general that it should work by methods and at a rate that its operator can follow~\cite{Bainbridge1983ironies}. For agents that build 3D scenes, the question is therefore what to show the user instead of code, so that the agents take over the repetitive work while the user can still shape the details.

\newlength{\gridw}\setlength{\gridw}{0.48\textwidth}
\newlength{\rowtop}\setlength{\rowtop}{\dimexpr(\gridw-0.5em)*1000/3407\relax}
\newlength{\rowbot}\setlength{\rowbot}{\dimexpr(\gridw-0.5em)*1000/2310\relax}
\begin{figure}[t]
  \centering
  \begin{minipage}[c]{\gridw}
    \begin{minipage}[t]{1.461\rowtop}\centering
      \includegraphics[height=\rowtop]{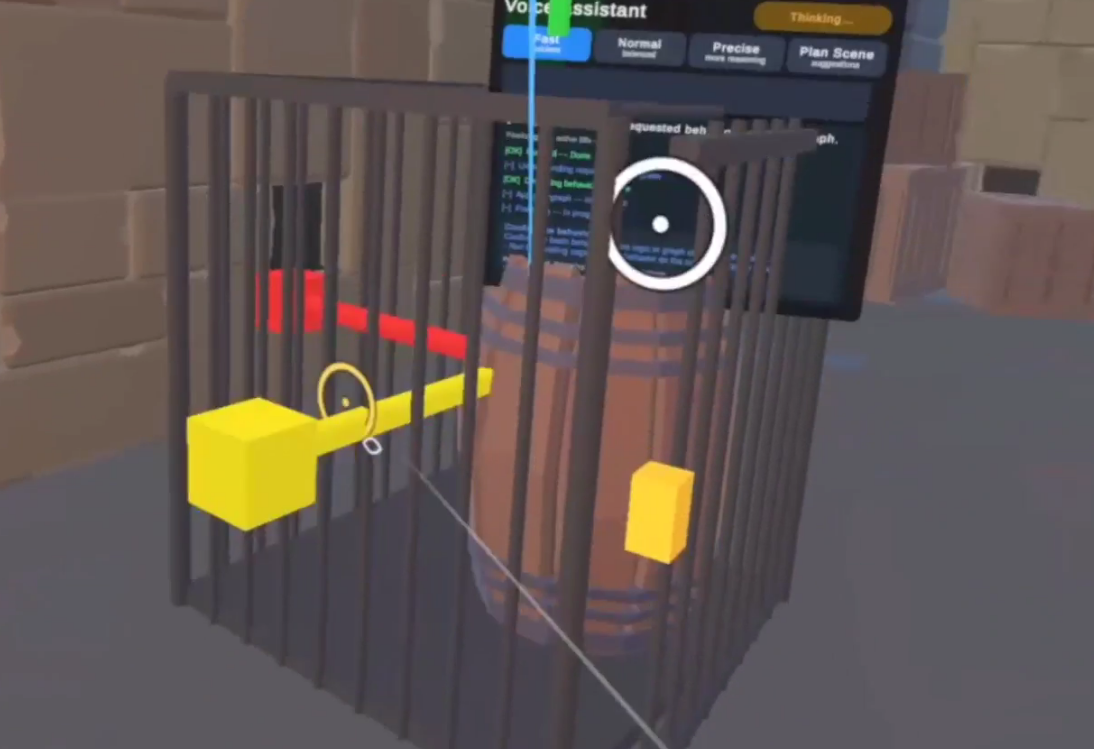}\\[-1pt]
      {\small (a) Moving an object}
    \end{minipage}\hfill
    \begin{minipage}[t]{1.946\rowtop}\centering
      \includegraphics[height=\rowtop]{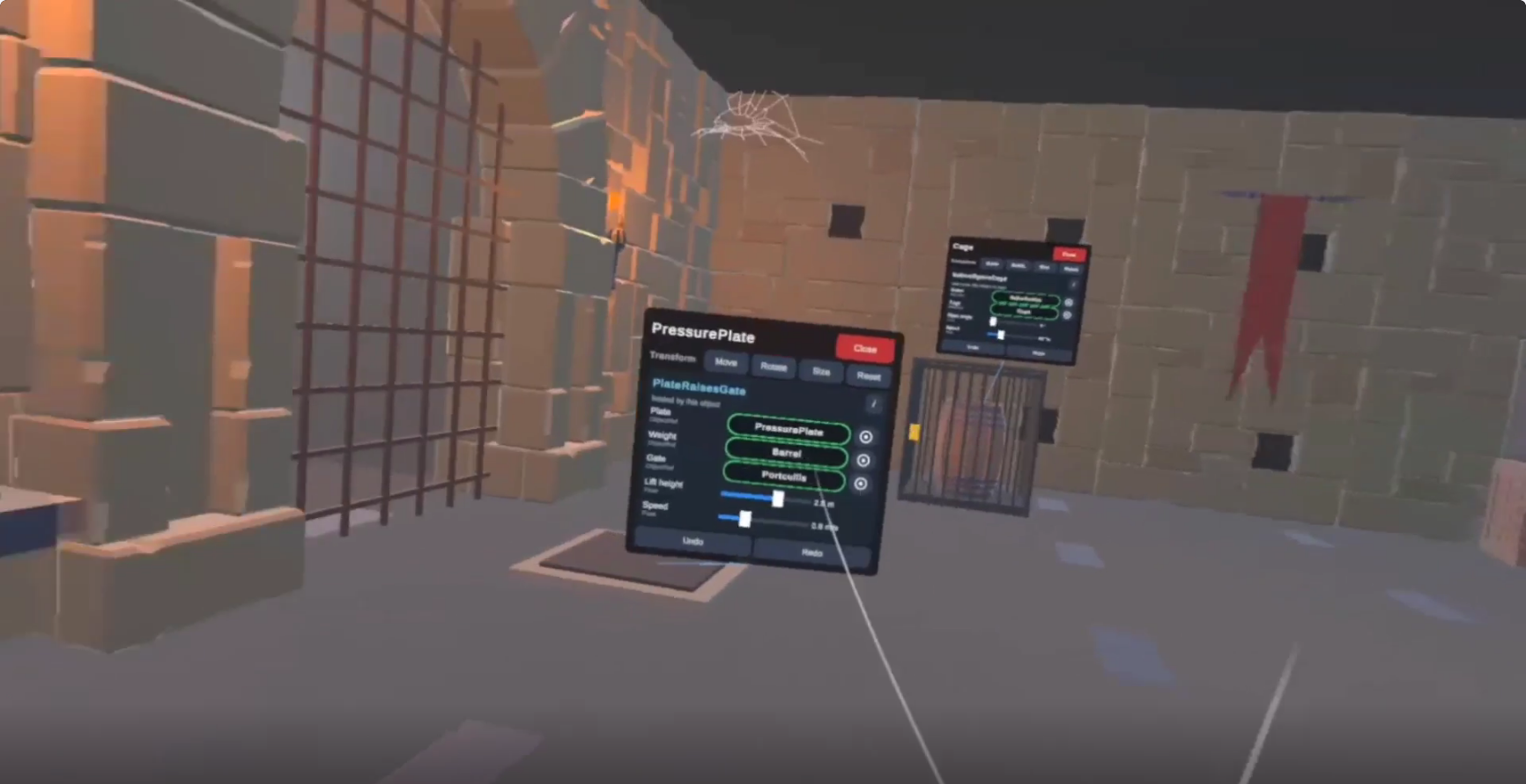}\\[-1pt]
      {\small (b) Panels at the objects}
    \end{minipage}\\[4pt]
    \begin{minipage}[t]{1.245\rowbot}\centering
      \includegraphics[height=\rowbot]{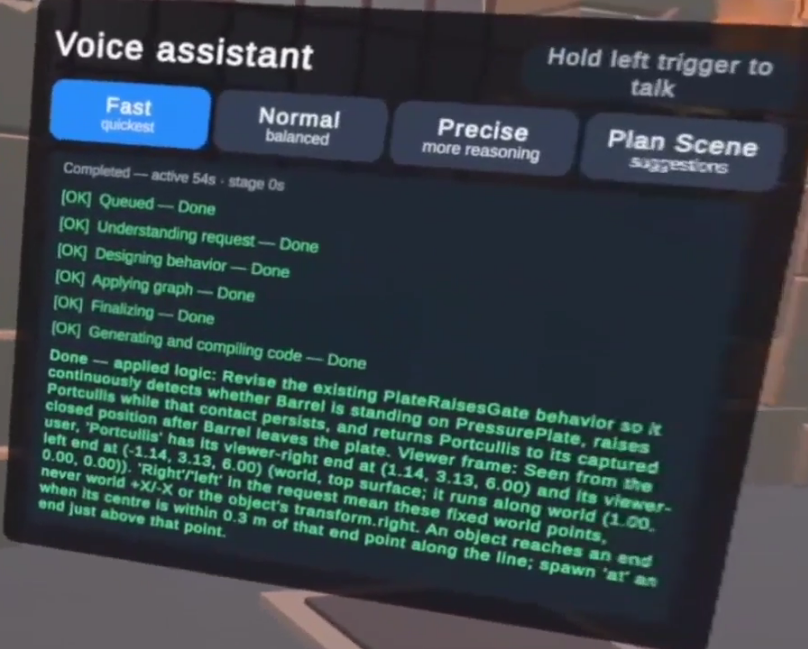}\\[-1pt]
      {\small (c) Voice panel}
    \end{minipage}\hfill
    \begin{minipage}[t]{1.065\rowbot}\centering
      \includegraphics[height=\rowbot]{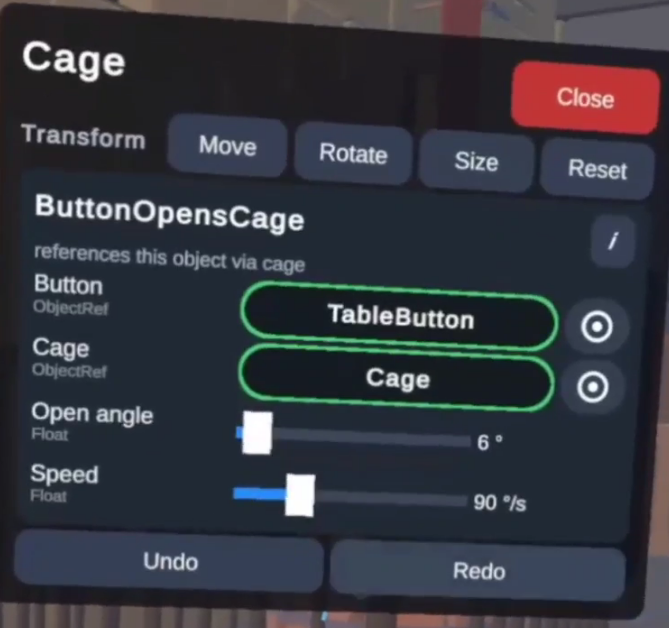}\\[-1pt]
      {\small (d) Behavior panel}
    \end{minipage}
  \end{minipage}\hfill
  \begin{minipage}[c]{0.50\textwidth}\centering
    \includegraphics[width=\linewidth]{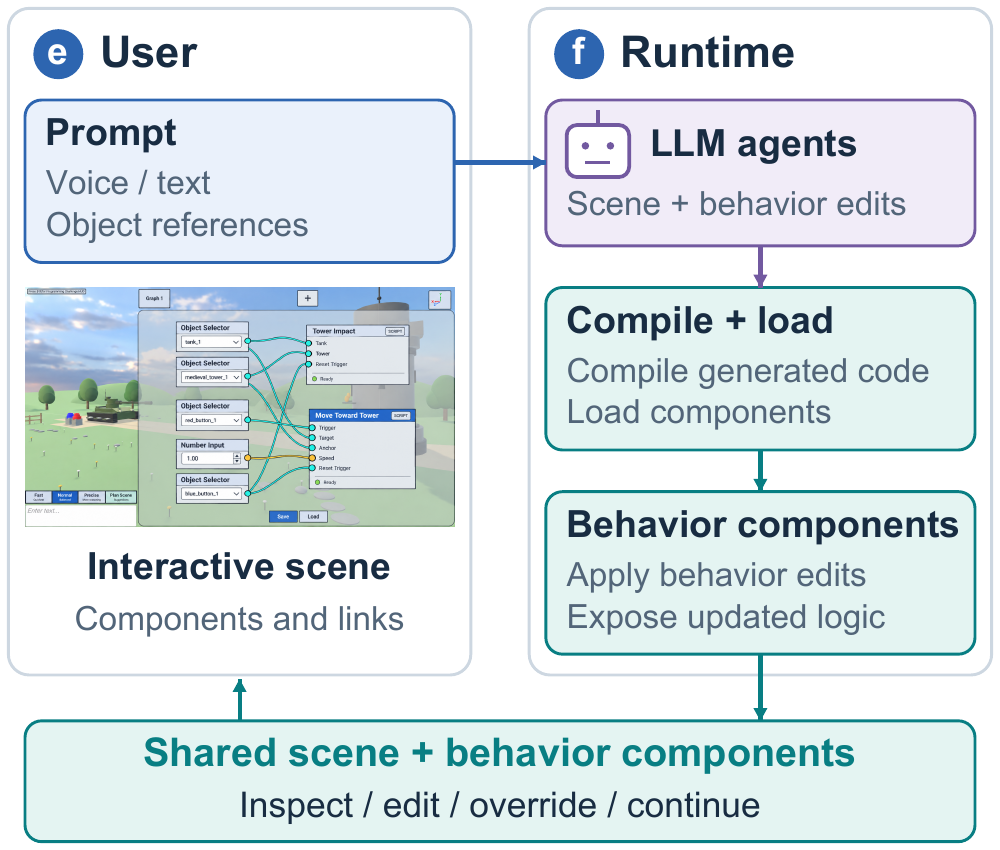}
  \end{minipage}
  \caption{\sys{}. Left: in a VR headset. (a) The user moves an object by hand while the agents work. (b) Panels at the objects list their behaviors. (c) The voice panel reports the stages of a request and what the agents changed. (d) The panel of one generated behavior shows the objects it refers to and its parameters, all editable. Right: system overview. (e) The user requests and edits; (f) the agents' edits are compiled and loaded at runtime.}
  \Description{Left: four in-headset screenshots. (a) A user grabs and moves a yellow lever inside a cage with the controller ray, while a floating voice-assistant panel shows that the agents are working. (b) A dungeon scene with a pressure plate, a portcullis, and a cage, with floating panels showing the behavior attached to the pressure plate and the cage. (c) A voice-assistant panel with Fast, Normal, Precise, and Plan Scene buttons and a list of completed processing stages. (d) The panel of a behavior named ButtonOpensCage, with object references for the button and the cage, sliders for open angle and speed, an info button, and Undo and Redo buttons. Right: two panels show the user (e) and the runtime (f). The user sends a voice or text prompt with object references to the LLM agents. The runtime compiles and loads generated components and exposes the updated behavior components. A bottom loop returns the shared scene and behavior components to the user to inspect, edit, override, and continue. The user panel contains a desktop screenshot of a tank and tower scene with connected object-selector, number-input, and script nodes.}
  \label{fig:teaser}
\end{figure}

Figure~\ref{fig:gap} shows the resulting gap: one approach offers control, the other saves effort. This leads to our research question: \emph{How can agents take over the manual effort of authoring interactive 3D scenes while developers keep control over the result?} Our approach is to show the agents' work in a form that developers can edit. The agents fill in what a request leaves open at two points: when they decide what to place and where, and when they decide how it behaves. At each point, the user needs something to check, adjust, and, where the agents misread the request, correct. There is evidence that such representations help with layout: in a study with 15 participants, VRCopilot's editable wireframes raised perceived agency over automatic creation, although manual creation was rated higher still~\cite{Zhang2024vrcopilot}. Whether the same holds for generated behavior is open.

We present \sys{} (Figures~\ref{fig:teaser} and~\ref{fig:desktop}), which lets the user move between asking the agents and editing by hand, for both the scene and the inputs of its behavior. Before objects are generated, the agents propose a layout plan of labeled 3D boxes, an idea that builds on EchoLadder's suggestions~\cite{Hou2025echoladder}. Once a behavior is generated, it appears as a node (in the headset, as a panel) whose inputs, such as the cart's launch speed, the user edits by hand without restarting the application. The generated code is not shown; Section~\ref{sec:discussion} returns to this choice. This paper makes three contributions:
\begin{itemize}
  \item \textbf{A working system} with a desktop and a headset front end, in which the user can edit the agents' work at both points: as a layout plan before objects are generated, and as behavior nodes or panels afterward.
  \item \textbf{A set of 24 built-in tasks} with automatic checks, which give users a starting point and make configurations of the agent pipeline comparable.
  \item \textbf{A desktop study} with 22 students that compares five configurations on 14 problems (Section~\ref{sec:study}), \textbf{and an evaluation plan} for the headset, which records what users change by hand and where they still need the agents or the code (Section~\ref{sec:discussion}).
\end{itemize}

\section{Related Work}
\label{sec:related}

\textbf{Generating scenes and behavior from requests:}
Some systems produce layouts and scenes from a text prompt~\cite{Feng2023layoutgpt, Yang2024holodeck, Sun2025procedural, Hu2024scenecraft, Yin2024text2vrscene}. Others also generate behavior, on the desktop~\cite{DeLaTorre2024llmr, Srinidhi2026genassist, Paduraru2026llm}, inside a headset~\cite{Giunchi2024dreamcodevr, Zhu2025agentar, Chen2025llmer}, or on a metaverse platform~\cite{Kurai2024magicitem}. In these systems, a behavior that comes out wrong is corrected by a further request or in the code itself. A request is slow, e.g., 91\,s on average for the full LLMR pipeline in an empty scene, and its result is not always easy to reverse; DreamCodeVR, for instance, had no undo~\cite{Giunchi2024dreamcodevr}. Participants in LLMR's study with 11 professionals said that for growing projects, editing code by hand might be faster than describing a change~\cite{DeLaTorre2024llmr}.

\textbf{Editing scenes and behavior by hand:}
Node and dataflow editors made behavior editable in VR, but only where it was authored by hand~\cite{Zhang2020flowmatic, Eroglu2024choose}. Among generative systems, VRCopilot's floor wireframes~\cite{Zhang2024vrcopilot} and EchoLadder's suggestions~\cite{Hou2025echoladder} concerned the scene before a change was made, not behavior. For generated behavior, ImoGenXR exposed the parameters and trigger of one script in menus~\cite{Limbert2025imogenxr}, AtomXR showed blocks that could be deleted but not edited~\cite{Cai2023atomxr}, and Tell-XR confirmed rules in dialogue~\cite{Carcangiu2025tellxr}.

\textbf{Steering agents through editable plans:}
Outside 3D authoring, editable plans and prompt trees have helped users steer agents and code generation~\cite{Feng2026cocoa, Mozannar2025magentic, Yen2024coladder}: with an editable plan, 16 computer science researchers rated steerability higher than with a chat interface to the same agent~\cite{Feng2026cocoa}. In 3D authoring, OrchestrXR~\cite{Liao2026orchestrxr} let users edit a scene graph and a script graph in a web interface before each stage was built, and revise the result through prompts. \sys{} instead keeps the inputs of a behavior editable by hand while the scene runs, on the desktop and in the headset.

\section{System}
\label{sec:system}

\begin{figure}[t]
  \centering
  \begin{minipage}[t]{0.245\linewidth}\centering
    \includegraphics[width=\linewidth]{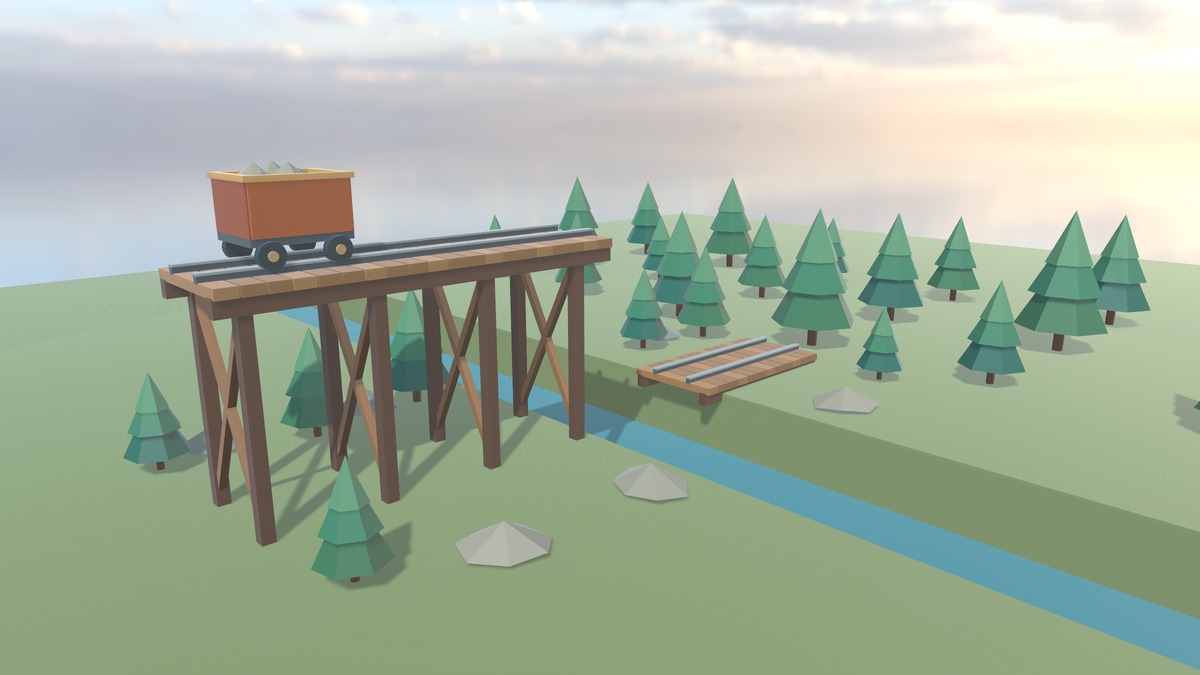}\\[2pt]
    \includegraphics[width=\linewidth]{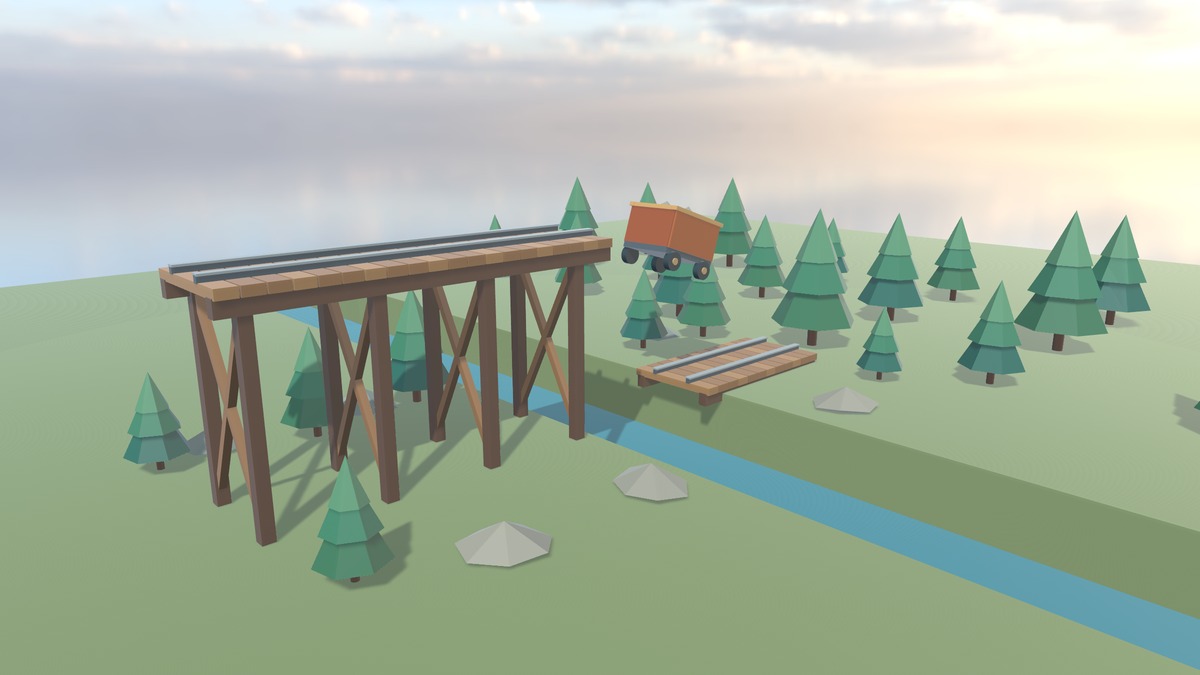}\\[-1pt]
    {\footnotesize (a) Build from scratch}
  \end{minipage}\hfill
  \begin{minipage}[t]{0.245\linewidth}\centering
    \includegraphics[width=\linewidth]{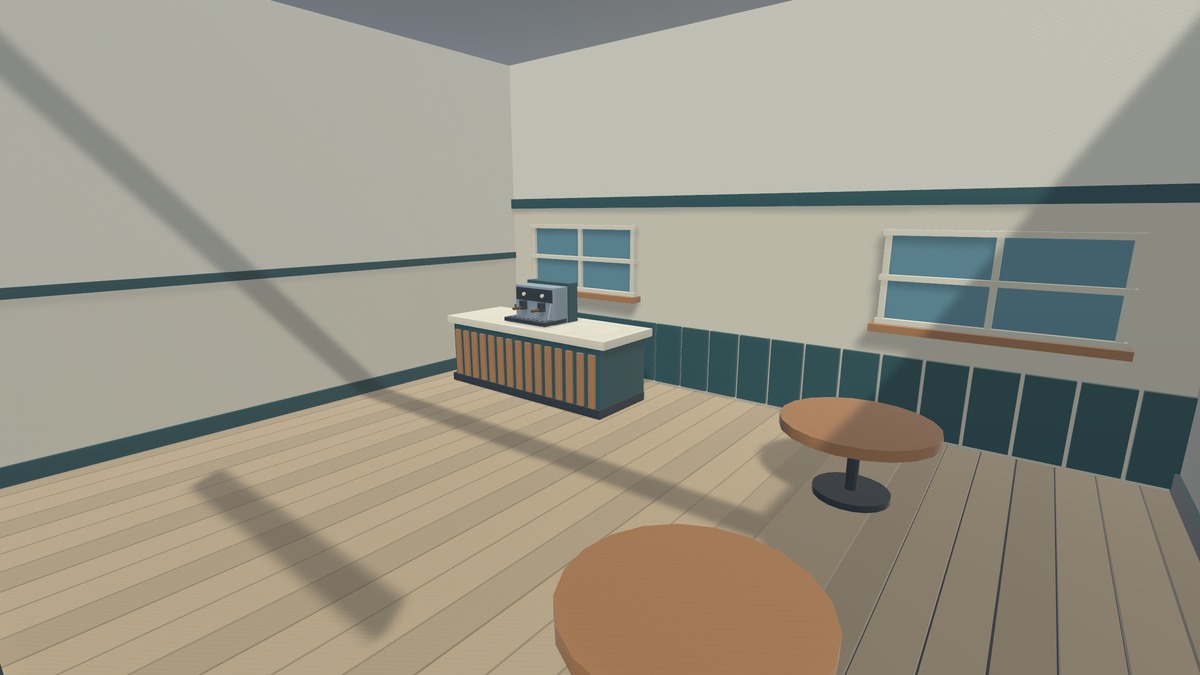}\\[2pt]
    \includegraphics[width=\linewidth]{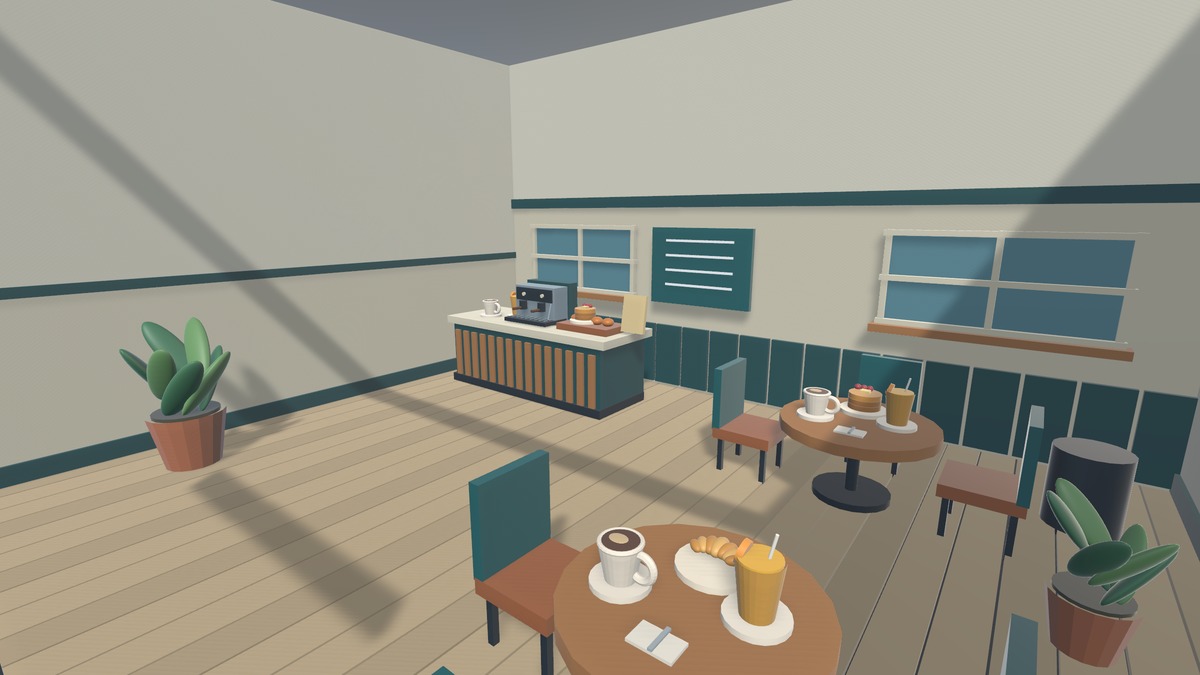}\\[-1pt]
    {\footnotesize (b) Scene expansion}
  \end{minipage}\hfill
  \begin{minipage}[t]{0.245\linewidth}\centering
    \includegraphics[width=\linewidth]{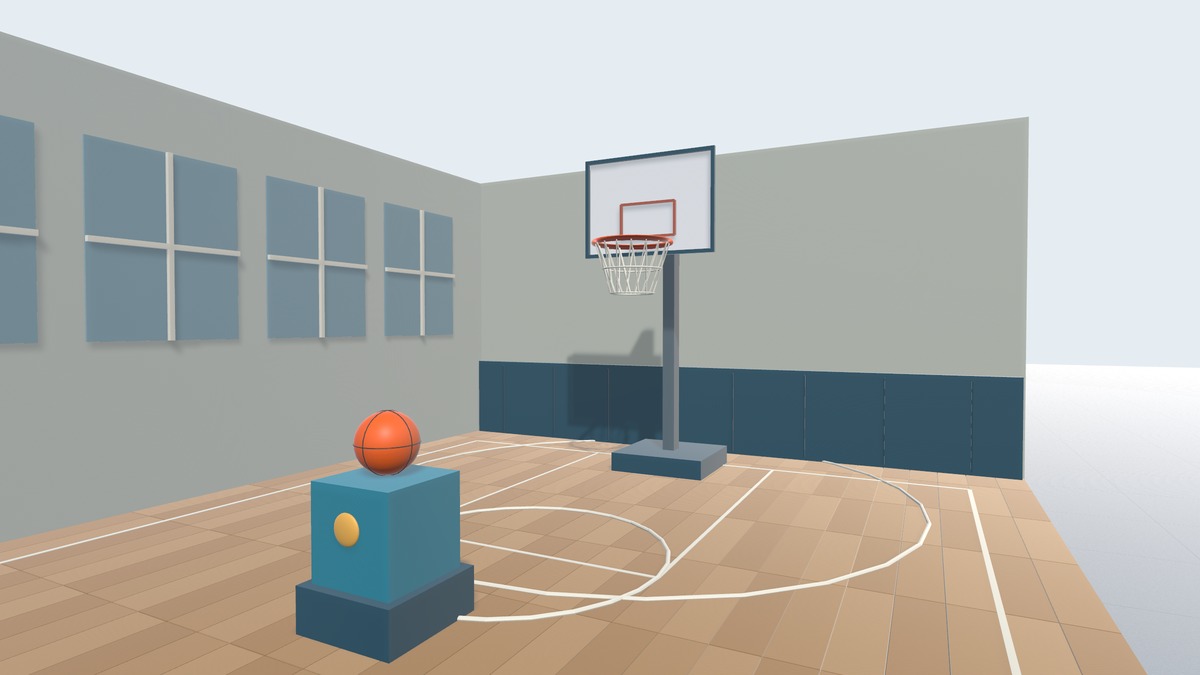}\\[2pt]
    \includegraphics[width=\linewidth]{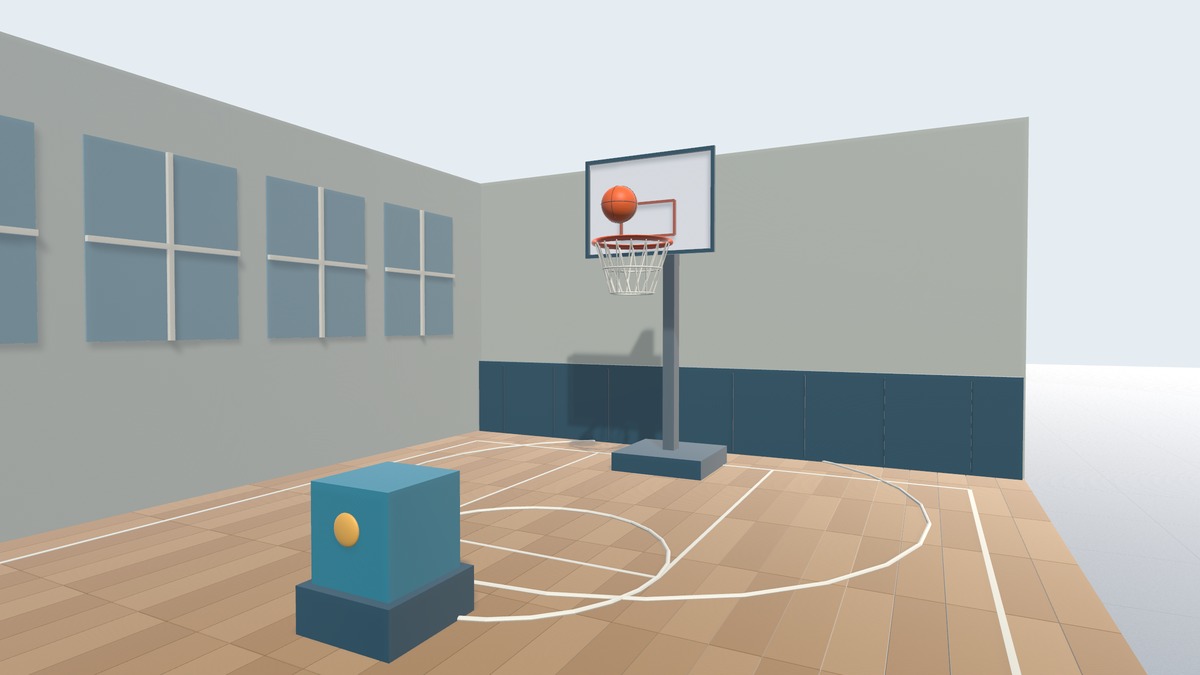}\\[-1pt]
    {\footnotesize (c) Behavior programming}
  \end{minipage}\hfill
  \begin{minipage}[t]{0.245\linewidth}\centering
    \includegraphics[width=\linewidth]{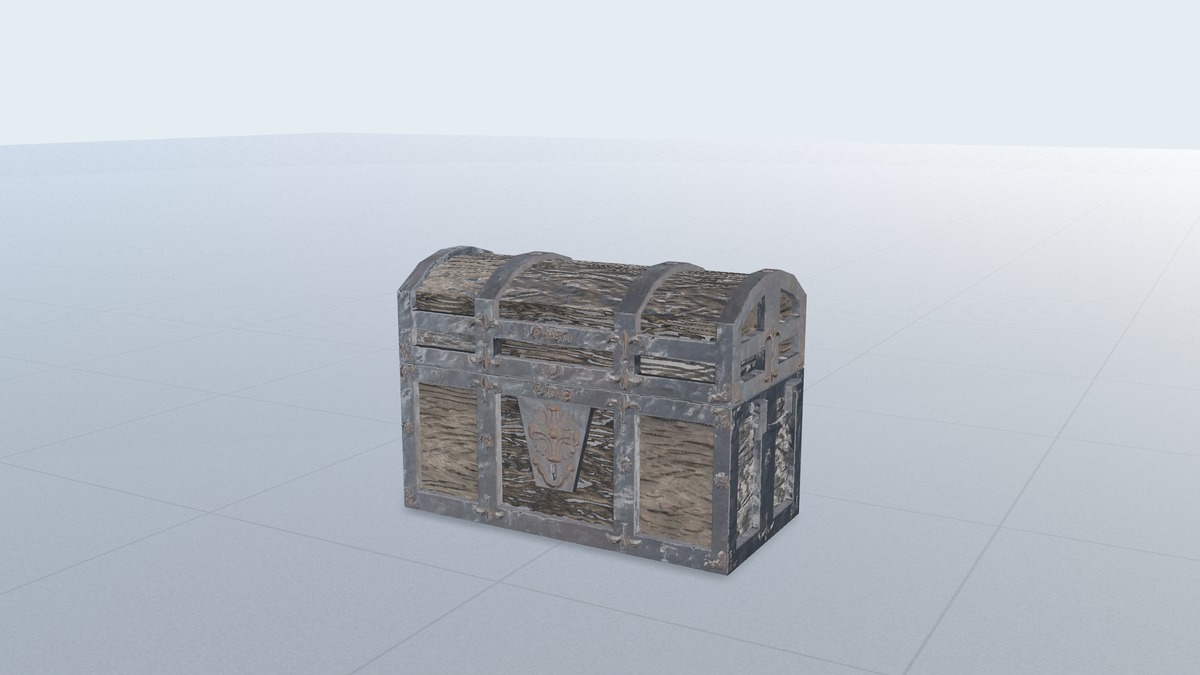}\\[2pt]
    \includegraphics[width=\linewidth]{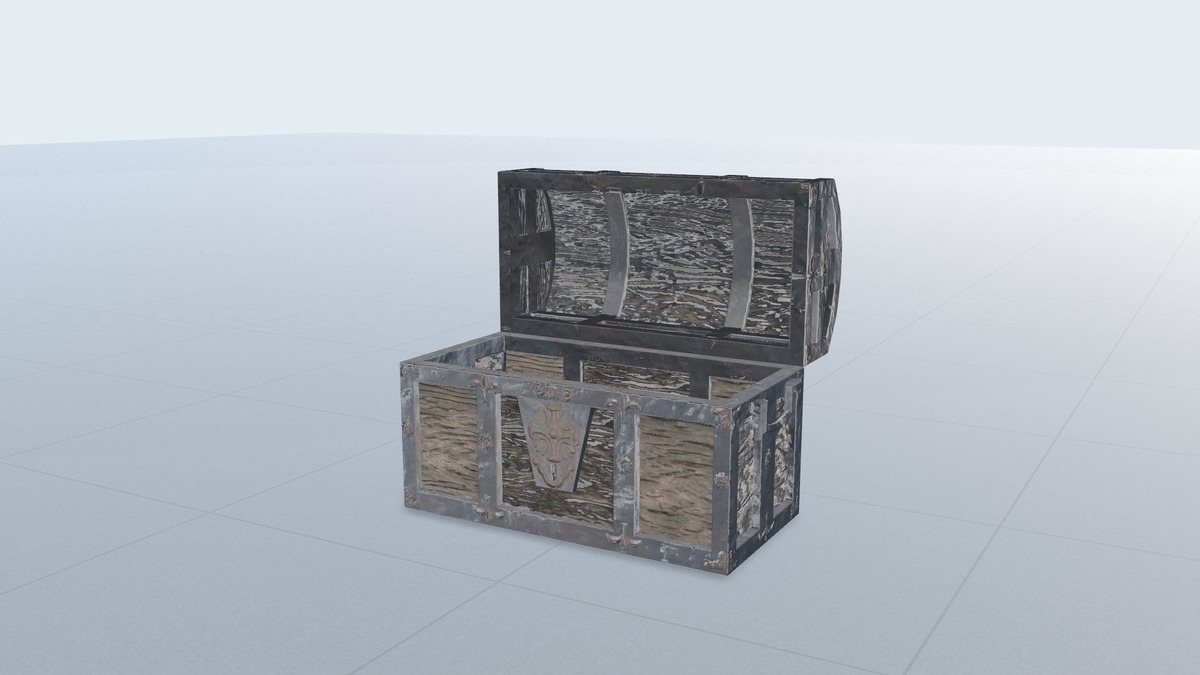}\\[-1pt]
    {\footnotesize (d) Debug and repair}
  \end{minipage}
    \caption{Four built-in tasks: (a) build from scratch (a minecart that launches when clicked, built in three steps); (b) scene expansion (furnishing a cafe); (c) behavior programming (a click-to-shoot basketball); (d) debug and repair (a chest that opens on approach). Top: start; bottom: a solved state.}
    \Description{Four columns each contain two perspective Unity captures, with the initial state above and the target state below. Build from scratch shows a minecart on an elevated timber railway and then in mid-jump toward a lower railway across a river. Scene expansion shows a starter cafe and a furnished interior with chairs, drinks, pastries, and plants. Behavior programming shows a basketball launcher in a gym, with the ball on the launcher and then near the hoop. Debug and repair shows a textured chest, closed and open.}
    \label{fig:task-examples}
\end{figure}

\sys{} has two Unity front ends built on the same agent pipeline (Figure~\ref{fig:teaser}e,~f). On the desktop, the user moves through the running scene in a first-person view and types requests; in a headset, requests are spoken. Such requests often point into the scene: in an elicitation study with a simulated agent, 37\% of 786 prompts from 22 people contained spatial references~\cite{AghelManesh2024prompt}. The object or spot under the crosshair or controller ray is therefore sent with the request.

\begin{figure}[t]
  \centering
  \newlength{\desktopw}
  \setlength{\desktopw}{0.95\textwidth}
  \newsavebox{\desktoppreviewstack}
  \newlength{\desktopimageheight}
  \sbox{\desktoppreviewstack}{%
    \begin{minipage}[b]{0.293\desktopw}\centering
      \includegraphics[width=\linewidth]{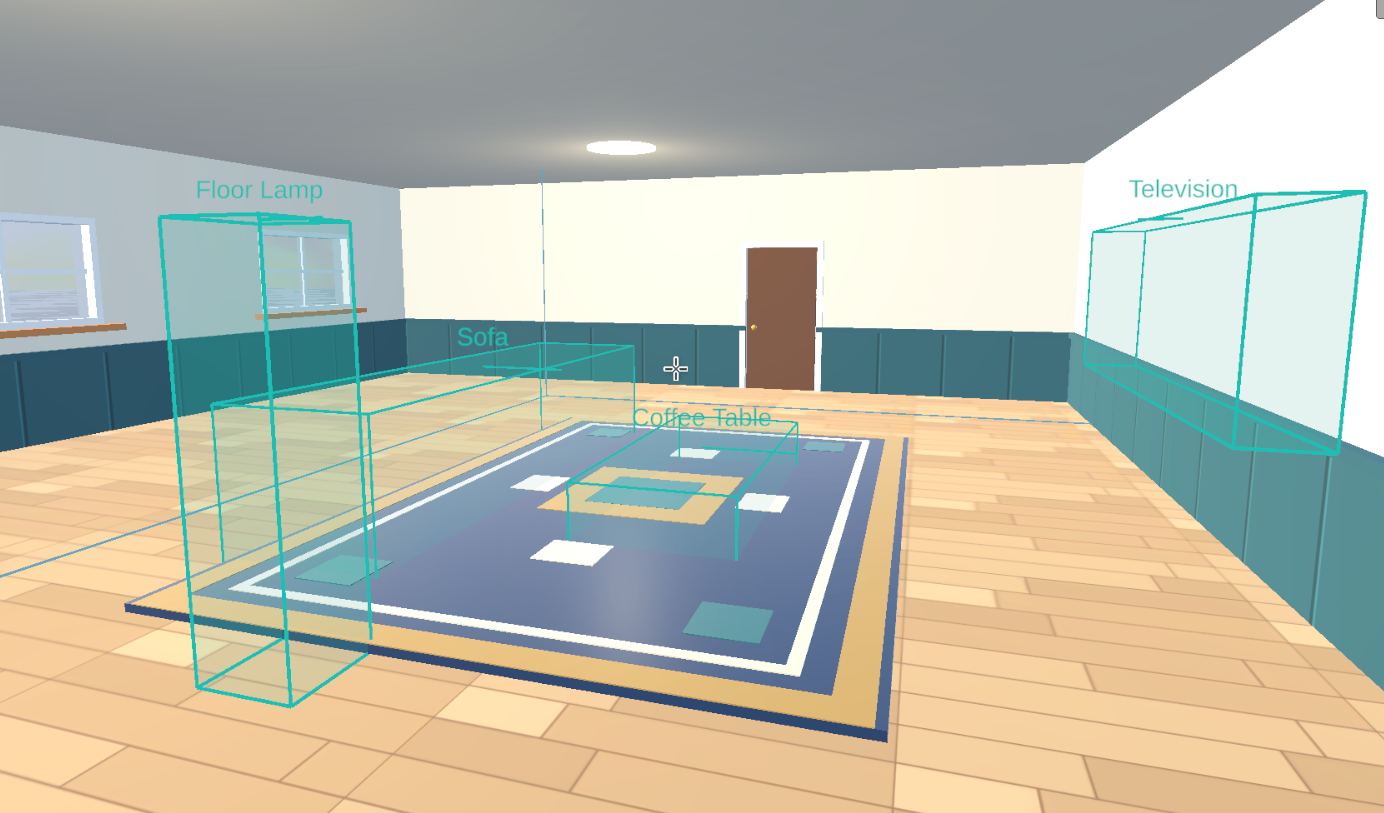}\\[-1pt]
      {\small (b) Layout plan}\\[4pt]
      \includegraphics[width=\linewidth]{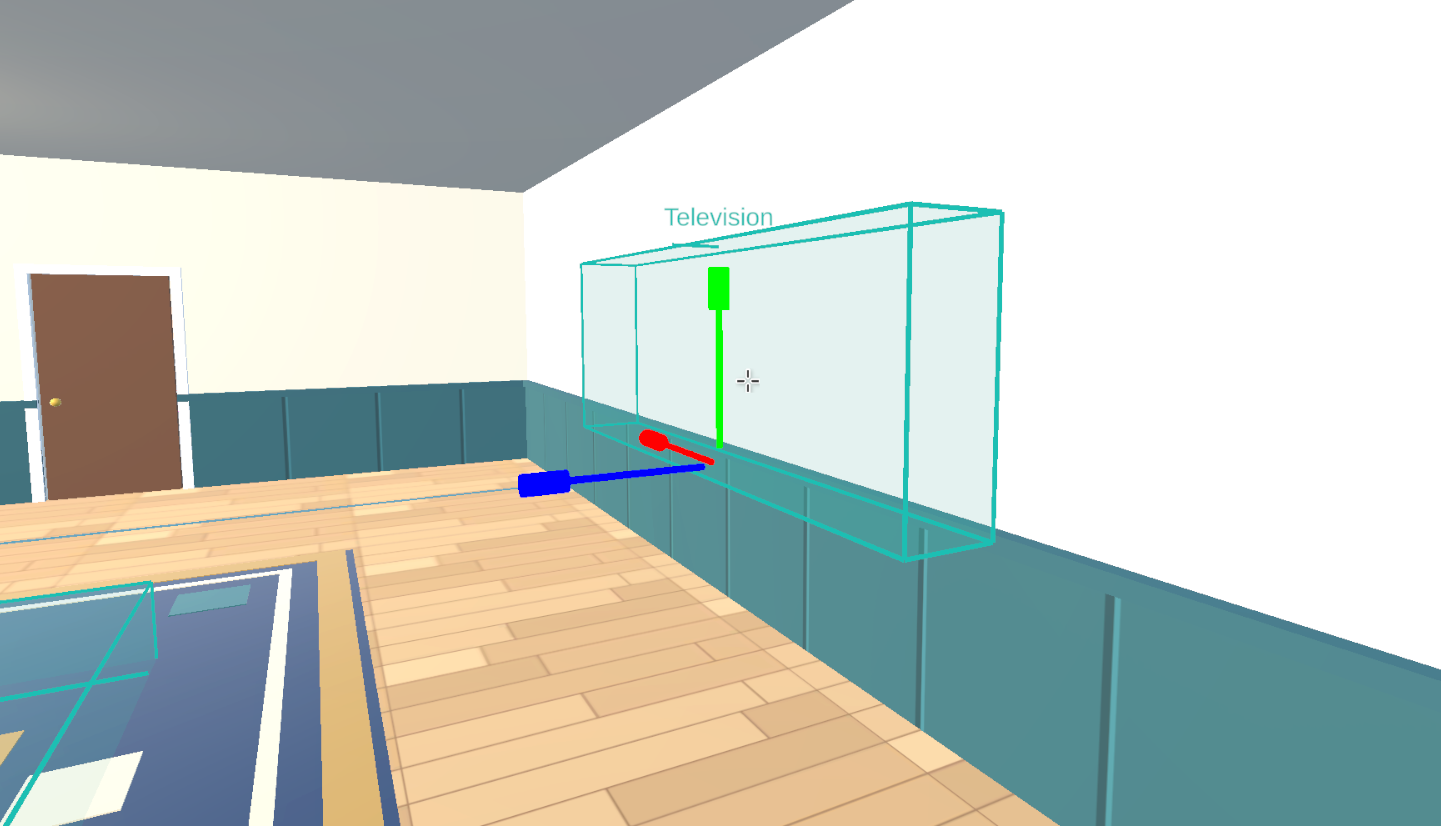}%
    \end{minipage}%
  }
  \setlength{\desktopimageheight}{\dimexpr\ht\desktoppreviewstack+\dp\desktoppreviewstack\relax}
  \begin{minipage}[b]{1.779\desktopimageheight}\centering
    \includegraphics[height=\desktopimageheight]{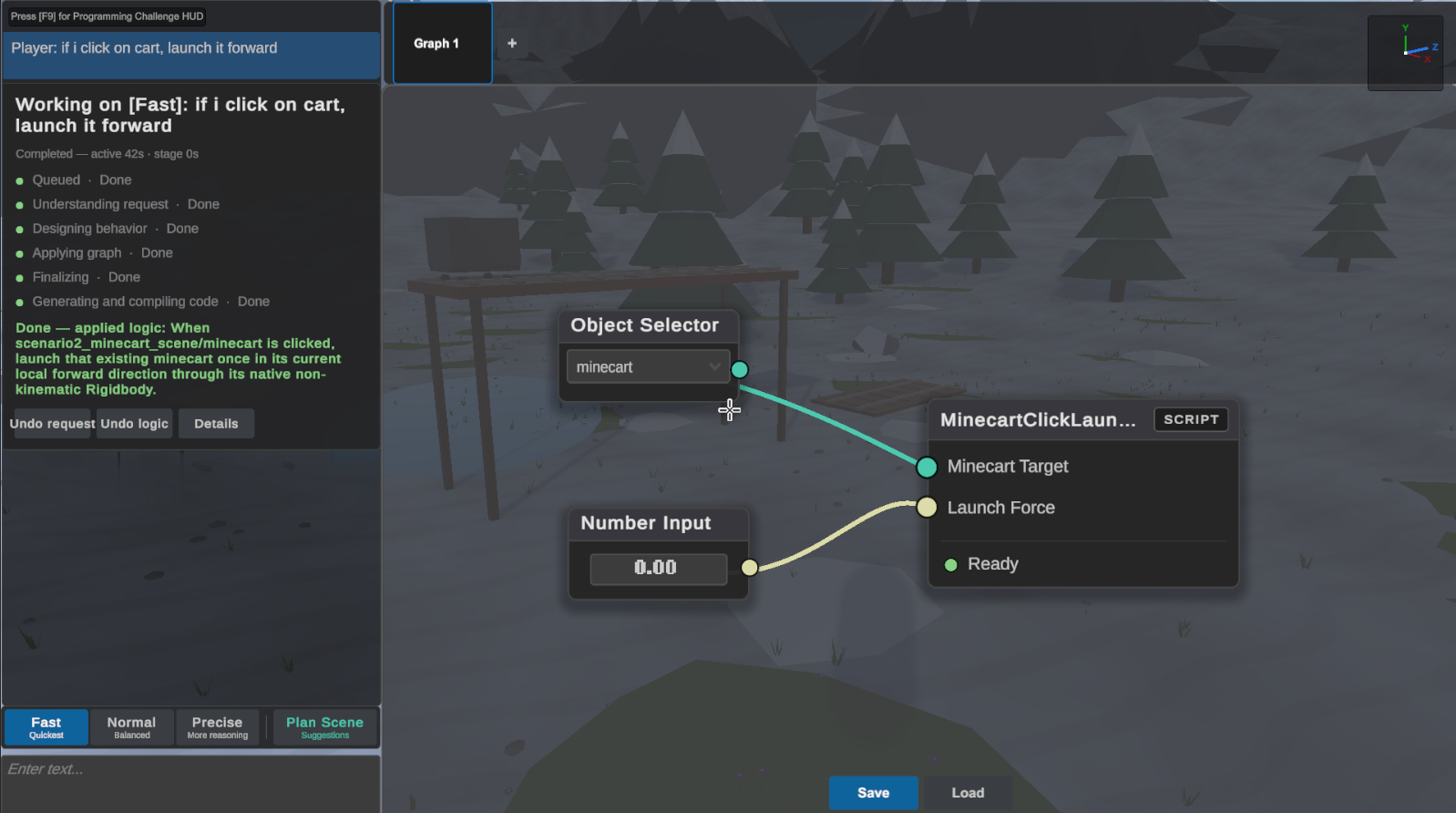}\\[-1pt]
    {\small (a) Request panel and node layout}
  \end{minipage}\hspace{0.02\desktopw}%
  \begin{minipage}[b]{0.293\desktopw}\centering
    \usebox{\desktoppreviewstack}\\[-1pt]
    {\small (c) Editing a box}
  \end{minipage}
  \caption{\sys{} on the desktop. (a) The request panel (left) lists the stages of a request and what the agents changed; the node layout (right) shows the generated behavior as one node, wired to an object selector and a number input for the launch force. (b) A layout plan of labeled boxes, before any object is generated. (c) The user moves one box with its handles.}
  \Description{Three desktop screenshots. (a) Left: a panel listing a completed request to launch a minecart forward when it is clicked, its processing stages, the applied logic, Undo request, Undo logic, and Details buttons, and Fast, Normal, Precise, and Plan Scene buttons. Right: a node layout over the scene with one Object Selector and one Number Input node connected by wires to one behavior node with the inputs Minecart Target and Launch Force, with Save and Load buttons. (b) Transparent cyan wireframe boxes labeled Sofa, Armchair, and Coffee Table on a checkered floor. (c) A cyan wireframe box labeled Television on a wall, with red, green, and blue axis handles for moving it.}
  \label{fig:desktop}
\end{figure}

\textbf{Agent pipeline:}
A router first classifies each request. A question is answered by an agent that reads the scene state and does not change it. A build request passes through agents for intent, object specification and placement, logic design, and edits to the node layout, and a code agent then writes the C\# for each new node. Each stage returns structured output that is validated before the next one runs. By default, all agents use GPT-5.6. The request panel lists the stages as they complete, followed by what was changed and, on demand, the assumptions the agents made (Figure~\ref{fig:desktop}a). For most requests, the user can undo either the whole request or only its logic.

\textbf{Layout plan:}
A misread request is cheaper to correct before anything is built. When a simulated agent marked in the scene how it had understood a request, 24 participants prevented about half of its scripted misinterpretations~\cite{Zhang2025prompting}. In the Plan Scene mode, the agents therefore answer a request such as ``furnish this room as a lounge'' with a layout plan, i.e., labeled 3D boxes for the objects they intend to create (Figure~\ref{fig:desktop}b). The user moves, rotates, and scales each box (Figure~\ref{fig:desktop}c), selects the boxes to build, and can revise, ask about, or cancel the plan in a further message. Only then are the selected objects generated. Unlike EchoLadder's text suggestions~\cite{Hou2025echoladder}, and VRCopilot's 2D floor wireframes~\cite{Zhang2024vrcopilot}, each box is a 3D proxy of an object that does not exist yet, edited in place.

\textbf{Behavior nodes:}
Each generated behavior appears as one node in a layout over the scene (Figure~\ref{fig:desktop}a). Its inputs are wired to object selectors, number inputs, and toggles, which the user edits or rewires by hand, and built-in nodes for distance, arithmetic, and comparison can be added in the same way.
The agents choose these inputs before writing any code. The logic-design agent lists them first, following rules in its prompt: each object that the behavior reads or moves becomes an object input, and each value that a user might want to tune, such as a speed or a delay, becomes a number input with a default value. The code agent then writes the behavior against this list. A value that the agents treat as fixed stays in the code and can be changed only by a further request.

\textbf{Runtime compilation:}
In a game engine, a code change usually means stopping, recompiling, and restarting. In \sys{}, generated C\# first passes a static check that rejects unsafe code and any file, process, or network access. A local service then compiles it and returns any errors to the code agent; the application loads the result while it runs. If new code throws an error within its first 30 frames, the change is rolled back to the last stable version. Parameter edits take effect at once. In 80 traced requests from our own trial runs, the model time per request had a median of 17.7\,s (interquartile range 6.0 to 41.1\,s); changing an input by hand avoids that wait.

\textbf{In the headset:}
A version of the same pipeline drives the front end for PC-tethered VR headsets (Figure~\ref{fig:teaser}a--d), where the plan boxes are edited with a controller. We found the node layout hard to use in a headset, so each object has a panel instead, which lists its behaviors with their parameters and the objects they refer to.

\textbf{Built-in tasks:}
A blank scene gives a new user little guidance on what to ask for, so \sys{} comes with 24 built-in tasks in the style of short coding exercises (Figure~\ref{fig:task-examples}). A task loads a starting scene and a goal: build a scene and its behavior from a description, expand a scene, program behavior for objects already in place, or repair a faulty behavior. A task panel lists the subtasks, runs their checks against the live scene, and counts how many have passed; scene-expansion tasks are instead graded from screenshots by an image-based model. %

\section{Desktop Study}
\label{sec:study}

We compared five configurations on the desktop: (A)~the full system with GPT-5.6; (B)~A without scene planning; (C)~A with GPT-4o; (D)~our Unity port of GenAssist~\cite{Srinidhi2026genassist} with GPT-5.6; and (E)~A without the node layout. The participants were 22 computer science and artificial intelligence students, all aged 20; 16 of them had never done 3D development, and four of the 22 took part in the pilot. They worked on 14 problems of the four task types in Figure~\ref{fig:task-examples}. Each result was scored from 0 to 10 by the task's checks, much as unit tests score the tasks of GameDevBench~\cite{Chi2026gamedevbench}, or, for scene expansion, by the image-based model. We report descriptive results only.

\begin{table}[t]
  \centering
  \small
  \caption{Desktop study: mean scores (0--10) by task type and over all 14 problems, and mean user prompts and time per problem. Each problem has equal weight. Best values are bold.}
  \label{tab:study}
  \setlength{\tabcolsep}{4.5pt}
  \begin{tabular}{lrrrrrrr}
    \toprule
    & \multicolumn{4}{c}{Score by task type (problems)} & \multicolumn{3}{c}{All problems} \\
    \cmidrule(lr){2-5}\cmidrule(lr){6-8}
    Configuration & Scratch (3) & Scene (3) & Behavior (3) & Repair (5) & Score & Prompts & Time (s) \\
    \midrule
    A: Full system, GPT-5.6 & \textbf{10.00} & \textbf{9.35} & \textbf{10.00} & \textbf{10.00} & \textbf{9.86} & \textbf{1.63} & \textbf{283.6} \\
    B: A without scene planning & \textbf{10.00} & 7.27 & \textbf{10.00} & \textbf{10.00} & 9.41 & 2.05 & 298.1 \\
    C: A with GPT-4o & 6.68 & 7.62 & 6.67 & 7.50 & 7.17 & 3.19 & 357.6 \\
    D: GenAssist port, GPT-5.6 & 7.40 & 6.05 & 7.33 & 7.07 & 6.98 & 2.67 & 344.4 \\
    E: A without node layout & \textbf{10.00} & 9.13 & \textbf{10.00} & 9.56 & 9.65 & 2.85 & 332.0 \\
    \bottomrule
  \end{tabular}
\end{table}

\textbf{Results:}
We read the results against the two parts of our research question: how much of the effort the agents take over, and whether users keep control. With the same model, the full system scored higher than the GenAssist port (9.86 against 6.98; Table~\ref{tab:study}), with 39\% fewer prompts (1.63 against 2.67 per problem) and 18\% less time (283.6 against 344.4\,s). Given the same pipeline, changing the model also produced a similar difference: with GPT-4o, our system's score fell to 7.17, close to that of the GenAssist port with GPT-5.6. For the first part, our pipeline let the agents take over more of the work: participants reached higher scores with fewer prompts and in less time. %

Removing scene planning (B) affected only the problems in which a scene had to be furnished. On these three problems, the mean fell from 9.35 to 7.27, while B still scored 10 on every other task type. Planning therefore seems most useful when a request leaves the layout open.

Removing the node layout (E) changed the score little (9.65 against 9.86). With the nodes, however, participants sent 43\% fewer prompts (1.63 against 2.85) and took 15\% less time (283.6 against 332.0\,s). This suggests, for the second part, that the nodes let participants make small edits and repairs themselves instead of asking the agents. Because the measures do not count edits by hand, the planned studies need to confirm that users had more control.

\textbf{Limits:}
The complete system achieved the maximum score on 11 of the 14 problems, meaning that the current task set is insufficient to assess its performance on more challenging problems. We plan to evaluate the system in the headset and on more challenging problems.

\section{Discussion and Evaluation Plan}
\label{sec:discussion}
The desktop study gives a first answer to our research question: the agents took over more of the effort than in the GenAssist port, and with editable nodes, users kept a similar score while asking the agents less often. Because users can build a scene one part at a time, they can also choose how much behavior each node holds, trading a higher level of abstraction for a program that is easier to understand and adjust. This control has limits: a behavior node exposes only the inputs it was generated with, so a change to its logic still needs the agents. 
In our trial runs, the agents also misread some requests, e.g., which axis was meant, and generated code can fail to compile. 
Neither hiding the code nor the panels and plan boxes in the headset have been tested with users yet.

Two studies will address what the desktop study did not measure: edits by hand, understanding of the VR program, and trust in the agents' work. (1)~In a formative study in the headset, HCI experts and programmers new to game engines will build scenes, repair seeded faults, and solve a complex task; we will record how they divide the task into nodes, how they respond to each proposal of the agents, and which errors they fix by hand. After each task, participants will rate their trust and explain or change the program without the agents. (2)~A controlled comparison will then test the choice about code: a summary of each behavior alone, code on request, or code beside the nodes or panels, with repair success, time, understanding, and trust as outcomes.

\section{Conclusion}
\label{sec:conclusion}

We presented \sys, in which LLM agents build an interactive 3D scene and show their work as a layout plan before generation and as behavior nodes or panels afterward. Users can thus leave the broad strokes to the agents and set the details themselves, e.g., the exact launch speed of a cart. More broadly, \sys{} suggests that agents need not hide their work to save effort: shown as plans and nodes that users can edit, it lets users decide, task by task, how much to leave to the agents and how much to set themselves. The headset studies will investigate when users edit instead of asking, how they divide a complex task into nodes, and whether showing code is necessary. %

\begin{acknowledgments}
This work was funded by the Federal Ministry of Research, Technology and Space (BMFTR) under grant number 16IW26002 (AMENABLE); the Lower Saxony Ministry of Science and Culture (MWK) in the zukunft.niedersachsen program; and the Endowed Chair of Applied Artificial Intelligence at the University of Oldenburg.
\end{acknowledgments}

\section*{Declaration on Generative AI}
The ideas, system design, studies, and results are the authors' own. During the preparation of this work, the author(s) used Claude (Anthropic) in order to: draft, refine, and proofread text. After using this tool, the author(s) reviewed and edited the content as needed and take(s) full responsibility for the publication's content.

\bibliography{referencesv2}

\begin{thebibliography}{34}
\expandafter\ifx\csname natexlab\endcsname\relax\def\natexlab#1{#1}\fi
\providecommand{\url}[1]{\texttt{#1}}
\providecommand{\href}[2]{#2}
\providecommand{\path}[1]{#1}
\providecommand{\DOIprefix}{doi:}
\providecommand{\ArXivprefix}{arXiv:}
\providecommand{\URLprefix}{URL: }
\providecommand{\Pubmedprefix}{pmid:}
\providecommand{\doi}[1]{\href{http://dx.doi.org/#1}{\path{#1}}}
\providecommand{\Pubmed}[1]{\href{pmid:#1}{\path{#1}}}
\providecommand{\bibinfo}[2]{#2}
\ifx\xfnm\relax \def\xfnm[#1]{\unskip,\space#1}\fi
\bibitem[{Tang et~al.(2025)Tang, Situ, Cui, Wu, and Huang}]{Tang2025llm}
\bibinfo{author}{Y.~Tang}, \bibinfo{author}{J.~Situ}, \bibinfo{author}{A.~Y.
  Cui}, \bibinfo{author}{M.~Wu}, \bibinfo{author}{Y.~Huang},
\newblock \bibinfo{title}{{LLM} integration in extended reality: A
  comprehensive review of current trends, challenges, and future perspectives},
\newblock in: \bibinfo{booktitle}{Proceedings of the 2025 CHI Conference on
  Human Factors in Computing Systems}, CHI '25, \bibinfo{publisher}{ACM},
  \bibinfo{year}{2025}. \DOIprefix\doi{10.1145/3706598.3714224}.
\bibitem[{Mozannar et~al.(2024)Mozannar, Bansal, Fourney, and
  Horvitz}]{Mozannar2024reading}
\bibinfo{author}{H.~Mozannar}, \bibinfo{author}{G.~Bansal},
  \bibinfo{author}{A.~Fourney}, \bibinfo{author}{E.~Horvitz},
\newblock \bibinfo{title}{Reading between the lines: Modeling user behavior and
  costs in {AI-Assisted} programming},
\newblock in: \bibinfo{booktitle}{Proceedings of the CHI Conference on Human
  Factors in Computing Systems}, CHI ’24, \bibinfo{publisher}{ACM},
  \bibinfo{year}{2024}, pp. \bibinfo{pages}{1--16}. \URLprefix
  \url{http://dx.doi.org/10.1145/3613904.3641936}.
  \DOIprefix\doi{10.1145/3613904.3641936}.
\bibitem[{Barke et~al.(2023)Barke, James, and Polikarpova}]{Barke2023grounded}
\bibinfo{author}{S.~Barke}, \bibinfo{author}{M.~B. James},
  \bibinfo{author}{N.~Polikarpova},
\newblock \bibinfo{title}{Grounded {Copilot}: How programmers interact with
  code-generating models},
\newblock \bibinfo{journal}{Proceedings of the ACM on Programming Languages}
  \bibinfo{volume}{7} (\bibinfo{year}{2023}) \bibinfo{pages}{85--111}.
  \URLprefix \url{http://dx.doi.org/10.1145/3586030}.
  \DOIprefix\doi{10.1145/3586030}.
\bibitem[{Ashtari et~al.(2020)Ashtari, Bunt, McGrenere, Nebeling, and
  Chilana}]{Ashtari2020creating}
\bibinfo{author}{N.~Ashtari}, \bibinfo{author}{A.~Bunt},
  \bibinfo{author}{J.~McGrenere}, \bibinfo{author}{M.~Nebeling},
  \bibinfo{author}{P.~K. Chilana},
\newblock \bibinfo{title}{Creating augmented and virtual reality applications:
  Current practices, challenges, and opportunities},
\newblock in: \bibinfo{booktitle}{Proceedings of the 2020 CHI Conference on
  Human Factors in Computing Systems}, CHI '20, \bibinfo{publisher}{ACM},
  \bibinfo{year}{2020}. \DOIprefix\doi{10.1145/3313831.3376722}.
\bibitem[{Amershi et~al.(2019)Amershi, Weld, Vorvoreanu, Fourney, Nushi,
  Collisson, Suh, Iqbal, Bennett, Inkpen, Teevan, Kikin-Gil, and
  Horvitz}]{Amershi2019guidelines}
\bibinfo{author}{S.~Amershi}, \bibinfo{author}{D.~Weld},
  \bibinfo{author}{M.~Vorvoreanu}, \bibinfo{author}{A.~Fourney},
  \bibinfo{author}{B.~Nushi}, \bibinfo{author}{P.~Collisson},
  \bibinfo{author}{J.~Suh}, \bibinfo{author}{S.~Iqbal}, \bibinfo{author}{P.~N.
  Bennett}, \bibinfo{author}{K.~Inkpen}, \bibinfo{author}{J.~Teevan},
  \bibinfo{author}{R.~Kikin-Gil}, \bibinfo{author}{E.~Horvitz},
\newblock \bibinfo{title}{Guidelines for human-{AI} interaction},
\newblock in: \bibinfo{booktitle}{Proceedings of the 2019 CHI Conference on
  Human Factors in Computing Systems}, CHI '19, \bibinfo{publisher}{ACM},
  \bibinfo{year}{2019}. \DOIprefix\doi{10.1145/3290605.3300233}.
\bibitem[{Wang et~al.(2024)Wang, Cheng, Ford, and
  Zimmermann}]{Wang2024investigating}
\bibinfo{author}{R.~Wang}, \bibinfo{author}{R.~Cheng},
  \bibinfo{author}{D.~Ford}, \bibinfo{author}{T.~Zimmermann},
\newblock \bibinfo{title}{Investigating and designing for trust in {AI-powered}
  code generation tools},
\newblock in: \bibinfo{booktitle}{The 2024 ACM Conference on Fairness,
  Accountability, and Transparency}, FAccT ’24, \bibinfo{publisher}{ACM},
  \bibinfo{year}{2024}, pp. \bibinfo{pages}{1475--1493}. \URLprefix
  \url{http://dx.doi.org/10.1145/3630106.3658984}.
  \DOIprefix\doi{10.1145/3630106.3658984}.
\bibitem[{Bainbridge(1983)}]{Bainbridge1983ironies}
\bibinfo{author}{L.~Bainbridge},
\newblock \bibinfo{title}{Ironies of automation},
\newblock \bibinfo{journal}{Automatica} \bibinfo{volume}{19}
  (\bibinfo{year}{1983}) \bibinfo{pages}{775--779}. \URLprefix
  \url{http://dx.doi.org/10.1016/0005-1098(83)90046-8}.
  \DOIprefix\doi{10.1016/0005-1098(83)90046-8}.
\bibitem[{Zhang and Oney(2020)}]{Zhang2020flowmatic}
\bibinfo{author}{L.~Zhang}, \bibinfo{author}{S.~Oney},
\newblock \bibinfo{title}{{FlowMatic}: An immersive authoring tool for creating
  interactive scenes in virtual reality},
\newblock in: \bibinfo{booktitle}{Proceedings of the 33rd Annual ACM Symposium
  on User Interface Software and Technology}, UIST ’20,
  \bibinfo{publisher}{ACM}, \bibinfo{year}{2020}, pp.
  \bibinfo{pages}{342--353}. \URLprefix
  \url{http://dx.doi.org/10.1145/3379337.3415824}.
  \DOIprefix\doi{10.1145/3379337.3415824}.
\bibitem[{Eroglu et~al.(2024)Eroglu, Schmitz, Sinke, Anders, Kuhlen, and
  Weyers}]{Eroglu2024choose}
\bibinfo{author}{S.~Eroglu}, \bibinfo{author}{P.~Schmitz},
  \bibinfo{author}{K.~Sinke}, \bibinfo{author}{D.~Anders},
  \bibinfo{author}{T.~W. Kuhlen}, \bibinfo{author}{B.~Weyers},
\newblock \bibinfo{title}{Choose your reference frame right: An immersive
  authoring technique for creating reactive behavior},
\newblock in: \bibinfo{booktitle}{30th ACM Symposium on Virtual Reality
  Software and Technology}, VRST ’24, \bibinfo{publisher}{ACM},
  \bibinfo{year}{2024}, pp. \bibinfo{pages}{1--11}. \URLprefix
  \url{http://dx.doi.org/10.1145/3641825.3687744}.
  \DOIprefix\doi{10.1145/3641825.3687744}.
\bibitem[{Zikas et~al.(2020)Zikas, Papagiannakis, Lydatakis, Kateros, Ntoa,
  Adami, and Stephanidis}]{Zikas2020immersive}
\bibinfo{author}{P.~Zikas}, \bibinfo{author}{G.~Papagiannakis},
  \bibinfo{author}{N.~Lydatakis}, \bibinfo{author}{S.~Kateros},
  \bibinfo{author}{S.~Ntoa}, \bibinfo{author}{I.~Adami},
  \bibinfo{author}{C.~Stephanidis},
\newblock \bibinfo{title}{Immersive visual scripting based on {VR} software
  design patterns for experiential training},
\newblock \bibinfo{journal}{The Visual Computer} \bibinfo{volume}{36}
  (\bibinfo{year}{2020}) \bibinfo{pages}{1965--1977}. \URLprefix
  \url{http://dx.doi.org/10.1007/s00371-020-01919-0}.
  \DOIprefix\doi{10.1007/s00371-020-01919-0}.
\bibitem[{Srinidhi et~al.(2026)Srinidhi, Singh, Lu, and
  Rowe}]{Srinidhi2026genassist}
\bibinfo{author}{S.~Srinidhi}, \bibinfo{author}{A.~Singh},
  \bibinfo{author}{E.~Lu}, \bibinfo{author}{A.~Rowe},
\newblock \bibinfo{title}{{GenAssist}: Interactive prompt-driven {XR} program
  generation},
\newblock in: \bibinfo{booktitle}{2026 IEEE Conference on Virtual Reality and
  3D User Interfaces (VR)}, \bibinfo{publisher}{IEEE}, \bibinfo{year}{2026},
  pp. \bibinfo{pages}{615--625}. \URLprefix
  \url{http://dx.doi.org/10.1109/vr67842.2026.00081}.
  \DOIprefix\doi{10.1109/vr67842.2026.00081}.
\bibitem[{Zhang et~al.(2024)Zhang, Pan, Gettig, Oney, and
  Guo}]{Zhang2024vrcopilot}
\bibinfo{author}{L.~Zhang}, \bibinfo{author}{J.~Pan},
  \bibinfo{author}{J.~Gettig}, \bibinfo{author}{S.~Oney},
  \bibinfo{author}{A.~Guo},
\newblock \bibinfo{title}{{VRCopilot}: Authoring {3D} layouts with generative
  {AI} models in {VR}},
\newblock in: \bibinfo{booktitle}{Proceedings of the 37th Annual ACM Symposium
  on User Interface Software and Technology}, UIST ’24,
  \bibinfo{publisher}{ACM}, \bibinfo{year}{2024}, pp. \bibinfo{pages}{1--13}.
  \URLprefix \url{http://dx.doi.org/10.1145/3654777.3676451}.
  \DOIprefix\doi{10.1145/3654777.3676451}.
\bibitem[{De~La~Torre et~al.(2024)De~La~Torre, Fang, Huang, Banburski-Fahey,
  Amores~Fernandez, and Lanier}]{DeLaTorre2024llmr}
\bibinfo{author}{F.~De~La~Torre}, \bibinfo{author}{C.~M. Fang},
  \bibinfo{author}{H.~Huang}, \bibinfo{author}{A.~Banburski-Fahey},
  \bibinfo{author}{J.~Amores~Fernandez}, \bibinfo{author}{J.~Lanier},
\newblock \bibinfo{title}{{LLMR}: Real-time prompting of interactive worlds
  using large language models},
\newblock in: \bibinfo{booktitle}{Proceedings of the CHI Conference on Human
  Factors in Computing Systems}, CHI ’24, \bibinfo{publisher}{ACM},
  \bibinfo{year}{2024}, pp. \bibinfo{pages}{1--22}. \URLprefix
  \url{http://dx.doi.org/10.1145/3613904.3642579}.
  \DOIprefix\doi{10.1145/3613904.3642579}.
\bibitem[{Giunchi et~al.(2024)Giunchi, Numan, Gatti, and
  Steed}]{Giunchi2024dreamcodevr}
\bibinfo{author}{D.~Giunchi}, \bibinfo{author}{N.~Numan},
  \bibinfo{author}{E.~Gatti}, \bibinfo{author}{A.~Steed},
\newblock \bibinfo{title}{{DreamCodeVR}: Towards democratizing behavior design
  in virtual reality with speech-driven programming},
\newblock in: \bibinfo{booktitle}{2024 IEEE Conference Virtual Reality and 3D
  User Interfaces (VR)}, \bibinfo{publisher}{IEEE}, \bibinfo{year}{2024}, pp.
  \bibinfo{pages}{579--589}. \URLprefix
  \url{http://dx.doi.org/10.1109/vr58804.2024.00078}.
  \DOIprefix\doi{10.1109/vr58804.2024.00078}.
\bibitem[{Hou et~al.(2025)Hou, Tian, Li, Ren, and Liu}]{Hou2025echoladder}
\bibinfo{author}{Z.~Hou}, \bibinfo{author}{J.~Tian}, \bibinfo{author}{N.~Li},
  \bibinfo{author}{F.~Ren}, \bibinfo{author}{C.~Liu},
\newblock \bibinfo{title}{{EchoLadder}: Progressive {AI}-assisted design of
  immersive {VR} scenes},
\newblock in: \bibinfo{booktitle}{Proceedings of the 38th Annual ACM Symposium
  on User Interface Software and Technology}, UIST '25,
  \bibinfo{publisher}{ACM}, \bibinfo{year}{2025}.
  \DOIprefix\doi{10.1145/3746059.3747659}.
\bibitem[{Feng et~al.(2023)Feng, Zhu, Fu, Jampani, Akula, He, Basu, Wang, and
  Wang}]{Feng2023layoutgpt}
\bibinfo{author}{W.~Feng}, \bibinfo{author}{W.~Zhu}, \bibinfo{author}{T.-J.
  Fu}, \bibinfo{author}{V.~Jampani}, \bibinfo{author}{A.~Akula},
  \bibinfo{author}{X.~He}, \bibinfo{author}{S.~Basu}, \bibinfo{author}{X.~E.
  Wang}, \bibinfo{author}{W.~Y. Wang},
\newblock \bibinfo{title}{{LayoutGPT}: Compositional visual planning and
  generation with large language models},
\newblock in: \bibinfo{booktitle}{Advances in Neural Information Processing
  Systems 36}, NeurIPS 2023, \bibinfo{publisher}{Neural Information Processing
  Systems Foundation, Inc. (NeurIPS)}, \bibinfo{year}{2023}, pp.
  \bibinfo{pages}{18225--18250}. \URLprefix
  \url{http://dx.doi.org/10.52202/075280-0802}.
  \DOIprefix\doi{10.52202/075280-0802}.
\bibitem[{Yang et~al.(2024)Yang, Sun, Weihs, Vanderbilt, Herrasti, Han, Wu,
  Haber, Krishna, Liu, Callison-Burch, Yatskar, Kembhavi, and
  Clark}]{Yang2024holodeck}
\bibinfo{author}{Y.~Yang}, \bibinfo{author}{F.-Y. Sun},
  \bibinfo{author}{L.~Weihs}, \bibinfo{author}{E.~Vanderbilt},
  \bibinfo{author}{A.~Herrasti}, \bibinfo{author}{W.~Han},
  \bibinfo{author}{J.~Wu}, \bibinfo{author}{N.~Haber},
  \bibinfo{author}{R.~Krishna}, \bibinfo{author}{L.~Liu},
  \bibinfo{author}{C.~Callison-Burch}, \bibinfo{author}{M.~Yatskar},
  \bibinfo{author}{A.~Kembhavi}, \bibinfo{author}{C.~Clark},
\newblock \bibinfo{title}{Holodeck: Language guided generation of {3D} embodied
  {AI} environments},
\newblock in: \bibinfo{booktitle}{2024 IEEE/CVF Conference on Computer Vision
  and Pattern Recognition (CVPR)}, \bibinfo{publisher}{IEEE},
  \bibinfo{year}{2024}, pp. \bibinfo{pages}{16277--16287}. \URLprefix
  \url{http://dx.doi.org/10.1109/cvpr52733.2024.01536}.
  \DOIprefix\doi{10.1109/cvpr52733.2024.01536}.
\bibitem[{Sun et~al.(2025)Sun, Han, Deng, Wang, Qin, and
  Gould}]{Sun2025procedural}
\bibinfo{author}{C.~Sun}, \bibinfo{author}{J.~Han}, \bibinfo{author}{W.~Deng},
  \bibinfo{author}{X.~Wang}, \bibinfo{author}{Z.~Qin},
  \bibinfo{author}{S.~Gould},
\newblock \bibinfo{title}{{3D-GPT}: Procedural {3D} modeling with large
  language models},
\newblock in: \bibinfo{booktitle}{2025 International Conference on 3D Vision
  (3DV)}, \bibinfo{publisher}{IEEE}, \bibinfo{year}{2025}, pp.
  \bibinfo{pages}{1253--1263}. \URLprefix
  \url{http://dx.doi.org/10.1109/3dv66043.2025.00119}.
  \DOIprefix\doi{10.1109/3dv66043.2025.00119}.
\bibitem[{Hu et~al.(2024)Hu, Iscen, Jain, Kipf, Yue, Ross, Schmid, and
  Fathi}]{Hu2024scenecraft}
\bibinfo{author}{Z.~Hu}, \bibinfo{author}{A.~Iscen}, \bibinfo{author}{A.~Jain},
  \bibinfo{author}{T.~Kipf}, \bibinfo{author}{Y.~Yue}, \bibinfo{author}{D.~A.
  Ross}, \bibinfo{author}{C.~Schmid}, \bibinfo{author}{A.~Fathi},
  \bibinfo{title}{{SceneCraft}: An {LLM} agent for synthesizing {3D} scene as
  {Blender} code}, \bibinfo{year}{2024}. \URLprefix
  \url{https://arxiv.org/abs/2403.01248}.
  \DOIprefix\doi{10.48550/ARXIV.2403.01248}.
\bibitem[{Yin et~al.(2024)Yin, Wang, Papatheodorou, and
  Hui}]{Yin2024text2vrscene}
\bibinfo{author}{Z.~Yin}, \bibinfo{author}{Y.~Wang},
  \bibinfo{author}{T.~Papatheodorou}, \bibinfo{author}{P.~Hui},
\newblock \bibinfo{title}{{Text2VRScene}: Exploring the framework of automated
  text-driven generation system for {VR} experience},
\newblock in: \bibinfo{booktitle}{2024 IEEE Conference Virtual Reality and 3D
  User Interfaces (VR)}, \bibinfo{publisher}{IEEE}, \bibinfo{year}{2024}, pp.
  \bibinfo{pages}{701--709}. \DOIprefix\doi{10.1109/VR58804.2024.00090}.
\bibitem[{Paduraru et~al.(2026)Paduraru, Mutu, and
  Stefanescu}]{Paduraru2026llm}
\bibinfo{author}{C.~Paduraru}, \bibinfo{author}{R.~Mutu},
  \bibinfo{author}{A.~Stefanescu},
\newblock \bibinfo{title}{{LLM} guided low code/no code synthesis: Visual
  scripting for games},
\newblock in: \bibinfo{booktitle}{Proceedings of the 18th International
  Conference on Agents and Artificial Intelligence (ICAART 2026), Volume 2},
  \bibinfo{publisher}{SCITEPRESS}, \bibinfo{year}{2026}, pp.
  \bibinfo{pages}{1612--1623}. \DOIprefix\doi{10.5220/0014345800004052}.
\bibitem[{Zhu et~al.(2025)Zhu, Hsia, Hu, Liu, Shi, and Ramani}]{Zhu2025agentar}
\bibinfo{author}{C.~Zhu}, \bibinfo{author}{S.-K. Hsia},
  \bibinfo{author}{X.~Hu}, \bibinfo{author}{Z.~Liu}, \bibinfo{author}{J.~Shi},
  \bibinfo{author}{K.~Ramani},
\newblock \bibinfo{title}{{agentAR}: Creating augmented reality applications
  with tool-augmented {LLM}-based autonomous agents},
\newblock in: \bibinfo{booktitle}{Proceedings of the 38th Annual ACM Symposium
  on User Interface Software and Technology}, UIST '25,
  \bibinfo{publisher}{ACM}, \bibinfo{year}{2025}.
  \DOIprefix\doi{10.1145/3746059.3747676}.
\bibitem[{Chen et~al.(2025)Chen, Wu, Lan, and Li}]{Chen2025llmer}
\bibinfo{author}{J.~Chen}, \bibinfo{author}{X.~Wu}, \bibinfo{author}{T.~Lan},
  \bibinfo{author}{B.~Li},
\newblock \bibinfo{title}{{LLMER}: Crafting interactive extended reality worlds
  with {JSON} data generated by large language models},
\newblock \bibinfo{journal}{IEEE Transactions on Visualization and Computer
  Graphics} \bibinfo{volume}{31} (\bibinfo{year}{2025})
  \bibinfo{pages}{2715--2724}. \URLprefix
  \url{http://dx.doi.org/10.1109/tvcg.2025.3549549}.
  \DOIprefix\doi{10.1109/tvcg.2025.3549549}.
\bibitem[{Kurai et~al.(2024)Kurai, Hiraki, Hiroi, Hirao, Perusquia-Hernandez,
  Uchiyama, and Kiyokawa}]{Kurai2024magicitem}
\bibinfo{author}{R.~Kurai}, \bibinfo{author}{T.~Hiraki},
  \bibinfo{author}{Y.~Hiroi}, \bibinfo{author}{Y.~Hirao},
  \bibinfo{author}{M.~Perusquia-Hernandez}, \bibinfo{author}{H.~Uchiyama},
  \bibinfo{author}{K.~Kiyokawa}, \bibinfo{title}{{MagicItem}: Dynamic behavior
  design of virtual objects with large language models in a consumer metaverse
  platform}, \bibinfo{year}{2024}. \URLprefix
  \url{https://arxiv.org/abs/2406.13242}.
  \DOIprefix\doi{10.48550/ARXIV.2406.13242}.
\bibitem[{Limbert and Karnik(2025)}]{Limbert2025imogenxr}
\bibinfo{author}{G.~Limbert}, \bibinfo{author}{A.~Karnik},
\newblock \bibinfo{title}{{ImoGenXR}: Investigating the impact on creativity
  support in a {Generative-AI} assisted immersive authoring workflow},
\newblock in: \bibinfo{booktitle}{2025 11th International Conference on Virtual
  Reality (ICVR)}, \bibinfo{publisher}{IEEE}, \bibinfo{year}{2025}, pp.
  \bibinfo{pages}{215--224}. \URLprefix
  \url{http://dx.doi.org/10.1109/icvr66534.2025.11172549}.
  \DOIprefix\doi{10.1109/icvr66534.2025.11172549}.
\bibitem[{Cai et~al.(2023)Cai, Ardayfio, Nguyen, Lin, and
  Glassman}]{Cai2023atomxr}
\bibinfo{author}{A.~Cai}, \bibinfo{author}{C.~Ardayfio},
  \bibinfo{author}{A.~Nguyen}, \bibinfo{author}{T.~Lin},
  \bibinfo{author}{E.~Glassman}, \bibinfo{title}{{AtomXR}: Streamlined {XR}
  prototyping with natural language and immersive physical interaction},
  \bibinfo{year}{2023}. \URLprefix \url{https://arxiv.org/abs/2311.11238},
  \bibinfo{note}{preprint, arXiv:2311.11238}.
\bibitem[{Carcangiu et~al.(2025)Carcangiu, Manca, Mereu, Santoro, Simeoli, and
  Spano}]{Carcangiu2025tellxr}
\bibinfo{author}{A.~Carcangiu}, \bibinfo{author}{M.~Manca},
  \bibinfo{author}{J.~Mereu}, \bibinfo{author}{C.~Santoro},
  \bibinfo{author}{L.~Simeoli}, \bibinfo{author}{L.~D. Spano},
  \bibinfo{title}{{Tell-XR}: Conversational end-user development of {XR}
  automations}, \bibinfo{year}{2025}. \URLprefix
  \url{https://arxiv.org/abs/2504.09104}, \bibinfo{note}{preprint,
  arXiv:2504.09104}.
\bibitem[{Feng et~al.(2026)Feng, Pu, Latzke, August, Siangliulue, Bragg, Weld,
  Zhang, and Chang}]{Feng2026cocoa}
\bibinfo{author}{K.~J.~K. Feng}, \bibinfo{author}{K.~Pu},
  \bibinfo{author}{M.~Latzke}, \bibinfo{author}{T.~August},
  \bibinfo{author}{P.~Siangliulue}, \bibinfo{author}{J.~Bragg},
  \bibinfo{author}{D.~S. Weld}, \bibinfo{author}{A.~X. Zhang},
  \bibinfo{author}{J.~C. Chang},
\newblock \bibinfo{title}{Cocoa: Co-planning and co-execution with {AI}
  agents},
\newblock in: \bibinfo{booktitle}{Proceedings of the 2026 CHI Conference on
  Human Factors in Computing Systems}, CHI '26, \bibinfo{publisher}{ACM},
  \bibinfo{year}{2026}. \DOIprefix\doi{10.1145/3772318.3791673}.
\bibitem[{Mozannar et~al.(2025)Mozannar, Bansal, Tan, Fourney, Dibia, Chen,
  Gerrits, Payne, Maldaner, Grunde-McLaughlin, Zhu, Bassman, Alber, Chang,
  Loynd, Niedtner, Kamar, Murad, Hosn, and Amershi}]{Mozannar2025magentic}
\bibinfo{author}{H.~Mozannar}, \bibinfo{author}{G.~Bansal},
  \bibinfo{author}{C.~Tan}, \bibinfo{author}{A.~Fourney},
  \bibinfo{author}{V.~Dibia}, \bibinfo{author}{J.~Chen},
  \bibinfo{author}{J.~Gerrits}, \bibinfo{author}{T.~Payne},
  \bibinfo{author}{M.~K. Maldaner}, \bibinfo{author}{M.~Grunde-McLaughlin},
  \bibinfo{author}{E.~Zhu}, \bibinfo{author}{G.~Bassman},
  \bibinfo{author}{J.~Alber}, \bibinfo{author}{P.~Chang},
  \bibinfo{author}{R.~Loynd}, \bibinfo{author}{F.~Niedtner},
  \bibinfo{author}{E.~Kamar}, \bibinfo{author}{M.~Murad},
  \bibinfo{author}{R.~Hosn}, \bibinfo{author}{S.~Amershi},
  \bibinfo{title}{{Magentic-UI}: Towards human-in-the-loop agentic systems},
  \bibinfo{year}{2025}. \URLprefix \url{https://arxiv.org/abs/2507.22358},
  \bibinfo{note}{preprint, arXiv:2507.22358}.
\bibitem[{Yen et~al.(2024)Yen, Zhu, Suh, Xia, and Zhao}]{Yen2024coladder}
\bibinfo{author}{R.~Yen}, \bibinfo{author}{J.~S. Zhu},
  \bibinfo{author}{S.~Suh}, \bibinfo{author}{H.~Xia},
  \bibinfo{author}{J.~Zhao},
\newblock \bibinfo{title}{{CoLadder}: Manipulating code generation via
  multi-level blocks},
\newblock in: \bibinfo{booktitle}{Proceedings of the 37th Annual ACM Symposium
  on User Interface Software and Technology}, UIST ’24,
  \bibinfo{publisher}{ACM}, \bibinfo{year}{2024}, pp. \bibinfo{pages}{1--20}.
  \URLprefix \url{http://dx.doi.org/10.1145/3654777.3676357}.
  \DOIprefix\doi{10.1145/3654777.3676357}.
\bibitem[{Liao et~al.(2026)Liao, Zhu, Ramani, and Popescu}]{Liao2026orchestrxr}
\bibinfo{author}{S.~Liao}, \bibinfo{author}{C.~Zhu},
  \bibinfo{author}{K.~Ramani}, \bibinfo{author}{V.~Popescu},
  \bibinfo{title}{{OrchestrXR}: A multi-agent system for idea-to-prototype {XR}
  study authoring}, \bibinfo{year}{2026}. \URLprefix
  \url{https://arxiv.org/abs/2607.01588}, \bibinfo{note}{preprint,
  arXiv:2607.01588}.
\bibitem[{Aghel~Manesh et~al.(2024)Aghel~Manesh, Zhang, Onishi, Hara, Bateman,
  Li, and Tang}]{AghelManesh2024prompt}
\bibinfo{author}{S.~Aghel~Manesh}, \bibinfo{author}{T.~Zhang},
  \bibinfo{author}{Y.~Onishi}, \bibinfo{author}{K.~Hara},
  \bibinfo{author}{S.~Bateman}, \bibinfo{author}{J.~Li},
  \bibinfo{author}{A.~Tang},
\newblock \bibinfo{title}{How people prompt generative {AI} to create
  interactive {VR} scenes},
\newblock in: \bibinfo{booktitle}{Proceedings of the 2024 ACM Designing
  Interactive Systems Conference}, DIS '24, \bibinfo{publisher}{ACM},
  \bibinfo{year}{2024}. \DOIprefix\doi{10.1145/3643834.3661547}.
\bibitem[{Zhang et~al.(2025)Zhang, Au~Yeung, Aurelia, Onishi, Chulpongsatorn,
  Li, and Tang}]{Zhang2025prompting}
\bibinfo{author}{T.~Zhang}, \bibinfo{author}{C.~Au~Yeung},
  \bibinfo{author}{E.~Aurelia}, \bibinfo{author}{Y.~Onishi},
  \bibinfo{author}{N.~Chulpongsatorn}, \bibinfo{author}{J.~Li},
  \bibinfo{author}{A.~Tang},
\newblock \bibinfo{title}{Prompting an embodied {AI} agent: How embodiment and
  multimodal signaling affects prompting behaviour},
\newblock in: \bibinfo{booktitle}{Proceedings of the 2025 CHI Conference on
  Human Factors in Computing Systems}, CHI '25, \bibinfo{publisher}{ACM},
  \bibinfo{year}{2025}. \DOIprefix\doi{10.1145/3706598.3713110}.
\bibitem[{Chi et~al.(2026)Chi, Fang, Yayavaram, Yayavaram, Karten, Wei, Chen,
  Wang, Chen, Talwalkar, and Donahue}]{Chi2026gamedevbench}
\bibinfo{author}{W.~Chi}, \bibinfo{author}{Y.~Fang},
  \bibinfo{author}{A.~Yayavaram}, \bibinfo{author}{S.~Yayavaram},
  \bibinfo{author}{S.~Karten}, \bibinfo{author}{Q.~A. Wei},
  \bibinfo{author}{R.~Chen}, \bibinfo{author}{A.~Wang},
  \bibinfo{author}{V.~Chen}, \bibinfo{author}{A.~Talwalkar},
  \bibinfo{author}{C.~Donahue},
\newblock \bibinfo{title}{{GameDevBench}: Evaluating agentic capabilities
  through game development},
\newblock in: \bibinfo{booktitle}{Proceedings of the 43rd International
  Conference on Machine Learning}, PMLR 306, \bibinfo{year}{2026}.
  \bibinfo{note}{ArXiv:2602.11103}.

\end{thebibliography}

\end{document}